\documentclass[twocolumn,preprintnumbers,amsmath,amssymb]{revtex4}
\usepackage{graphicx} 
\usepackage{setspace} 
\usepackage{dcolumn} 
\usepackage{bm} 
\usepackage{natbib}
\usepackage{hyperref}
\hypersetup{colorlinks=true,linkcolor=blue,citecolor=blue,urlcolor=blue}
\usepackage{epsfig}
\usepackage{amsmath}
\begin{document}
\title{Electrical Transport and Mechanical Performance of Expandable Graphite-Carbon Fiber modified Portland Slag and Pozzolana Cement Composites}
\author{Mohammad Irshad Ansari$^a$}
\author{Ashutosh Kumar$^{a,}$\footnote{Email: ashutosh@iitbhilai.ac.in}}
\author{Rajiv Prakash$^{a,}$\footnote{Email: rajivprakash@iitbhilai.ac.in}}
\affiliation{Functional Materials Laboratory, Department of Materials Science and Metallurgical Engineering, Indian Institute of Technology Bhilai, Chhattisgarh 491002, India}

\date{\today}
\begin{abstract}
Electrically conductive cementitious composites offer opportunities for developing multifunctional construction materials. However, achieving improved electrical conductivity while maintaining adequate mechanical performance remains challenging. In this work, Portland Slag Cement (PSC) and Pozzolana Portland Cement (PPC) mortars were modified with 0--2.5 wt.\% expandable graphite (EG), followed by the incorporation of 0.2 wt.\% carbon fiber (CF) and 0.5 wt.\% superplasticizer (SP) to develop hybrid conductive composites. The structural, microstructural, mechanical, and electrical properties were investigated using X-ray diffraction, Fourier-transform infrared spectroscopy, field-emission scanning electron microscopy, compressive-strength measurements, and electrical-resistivity measurements. The hybrid PSC-based composites exhibited 28-day compressive strengths of 32.21--36.01 MPa, whereas the corresponding PPC-based composites exhibited strengths of 40.08--44.79 MPa. The incorporation of the hybrid EG+CF substantially reduced the electrical resistivity compared to EG alone, ($\sim$3-4 orders of magnitude at 25$^{\circ}$) and $\sim$77\% fractional change in resistance is observed over a temperature range from 25$^{\circ}$C to 150$^{\circ}$C). Temperature-dependent measurements revealed a pronounced influence of thermal conditioning on electrical transport, while load-dependent measurements demonstrated changes in the electrical response under applied mechanical loading. The findings highlight the importance of binder composition, conductive-filler loading, and specimen conditioning in determining the mechanical and electrical performance of hybrid carbonaceous-filler-modified cementitious composites.\\ 

\end{abstract}
\maketitle
\section{Introduction}
Self-sensing cementitious composites have emerged as a promising class of multifunctional materials capable of providing real-time information on structural strain, damage, and environmental conditions without relying on embedded or externally attached sensors. The incorporation of electrically conductive fillers into cement matrices enables tunable electrical properties that can be correlated with mechanical loading, temperature, moisture, and microstructural changes~\cite{han2015intrinsic, han2020review}.\\
Ordinary Portland Cement production is energy intensive and contributes substantially to anthropogenic CO$_2$ emissions, making clinker reduction an important strategy for lowering the environmental impact of cementitious materials~\cite{andrew2019global}. Portland slag cement (PSC) and Portland pozzolana cement (PPC) achieve this reduction by incorporating ground granulated blast-furnace slag and fly ash, respectively. Besides decreasing the clinker fraction, these supplementary constituents can alter hydration kinetics, refine the pore network, and improve later-age durability and workability, although the magnitude of these benefits depends on binder composition and curing history~\cite{bignozzi2011sustainable,thwe2025utilization}.\\
The primary strategy for imparting such functionalities in the cement matrix is via the addition of functional fillers. Carbon fibres~\cite{wu2024smart, zhao2024effect, you2020influence, han2021study, teomete2015measurement, allam2022self}, carbon nanotubes (CNT), carbon black (CB)~\cite{gwon2023self, li2024fabrication,li2025mechanical, kang2024development}, expandable graphite (EG)~\cite{wu2023construction}, carbon nanotubes~\cite{le2024self}, conductive industrial by-products~\cite{le2024self, piro2023compressive} etc. have been investigated as functional fillers to enhance both mechanical performance and sensitivity in OPC~\cite{huang2018self, dinesh2022electro, roshan2023application, yildirim2020self, ren2022mechanical, nalon2020effects}. In particular, the addition of 15\% steel-slag in OPC showed $\sim$15\% enhancement in compressive strength along with 64\% piezoresistive response~\cite{piro2023compressive}. EG and carbon fibers (CF) have also shown promising mechanical and sensing performance in OPC-based composites~\cite{GIERGICZNY2019105826}. Similarly, CB~\cite{hao2025fabrication, nalon2023effects, hou2026development, kang2025synergistic,li2020conductivity} and polypropylene (PP) fibers~\cite{li2020conductivity,sever2013electrical,dong2020piezoresistivity} demonstrated conductive cement composites. Increasing polypropylene-fibre content reduces compressive strength slightly, it leads to improve piezoresistive response by modifying crack development and conductive-path continuity.~\cite{ahmed2022electrical}. In carbon nanofibers (CNFs)-based cement composites, the electrical resistivity ($\rho$) decreases with increasing CNF content up to 2.5 wt.\% with optimal self-sensing performance~\cite{wang2020electrical}. Composites incorporating 1\% CNTs and 5\% EG exhibited resistivity values of 50--75~$\Omega\cdot$cm under fully saturated conditions over a temperature range of 0--60~$^\circ$C~\cite{del2021temperature, demirciliouglu2019temperature}.\\
The development of electrically functional cementitious composites has extended beyond conventional Portland cement to include systems containing fly ash, blast-furnace slag, and other supplementary cementitious materials. Vilaplana et al.~\cite{vilaplana2013self} investigated CF-reinforced alkali-activated blast-furnace slag composites and demonstrated that the incorporation of conductive fibers substantially reduced $\rho$ while enabling the detection of strain and damage through changes in electrical response. Similarly, Ghafari et al.~\cite{ghafari2018evaluation} investigated the strength development of cement pastes containing supplementary cementitious materials using piezoelectric-based electromechanical impedance measurements, establishing the potential of electrical monitoring techniques for assessing the mechanical evolution of blended cement systems. Luo et al.~\cite{luo2023effect} examined graphite-modified cement and alkali-activated fly ash/slag composites and demonstrated that graphite dispersion, binder characteristics, and pore structure significantly influence the self-sensing behavior. More recently, Lu et al.~\cite{lu2025self} investigated steel-fiber-reinforced alkali-activated fly ash/slag mortars and demonstrated that fiber geometry and concentration influence $\rho$, piezoresistive response, and crack-detection capability. Collectively, these investigations highlight the importance of binder composition and conductive-filler characteristics in determining the electrical and electromechanical performance of cementitious composites.\\
However, the combined influence of EG and CF on the electrical transport and mechanical properties of commercially formulated PSC and PPC mortars remains comparatively less explored. In particular, the distinct binder compositions of PSC and PPC may influence hydration-product development, microstructural characteristics, moisture retention, and the distribution of conductive fillers within the cementitious matrix. Consequently, the relationship between $\rho$ and mechanical performance may differ between these two binder systems, even at identical conductive-filler concentrations. A comparative investigation of PSC- and PPC-based mortars containing EG and CF is therefore useful for understanding the influence of binder composition and hybrid-filler incorporation on electrical transport and compressive strength. In the present work, the influence of EG and hybrid EG+CF on the structural, mechanical, and electrical properties of PSC and PPC mortars was systematically investigated. EG was incorporated at concentrations ranging from 0 to 2.5 wt.\%, and the resulting composites were characterized using X-ray diffraction (XRD), Fourier-transform infrared spectroscopy (FTIR), field-emission scanning electron microscopy (FESEM), compressive-strength measurements, and electrical resistivity measurements at different curing ages. Subsequently, a fixed concentration of 0.2 wt.\% CF was incorporated alongside EG and 0.5 wt.\% superplasticizer (SP) to examine the influence of the hybrid EG+CF incorporation on electrical transport and mechanical performance. Temperature-dependent and load-dependent electrical measurements were performed to investigate the electrical response under different experimental conditions. Particular emphasis was placed on examining the relationship between conductive-filler concentration, binder composition, electrical resistivity, and compressive strength. The comparative investigation provides insight into the development of electrically functional PSC- and PPC-based cementitious composites for potential construction applications.\\
\section{Experimental Details}
\subsection{Raw Materials}
Commercial Portland slag cement and Portland pozzolana cement supplied by JK Lakshmi Cement Limited, Ahirwara, Durg, India, served as the two binder systems. Standard sand fractions corresponding to Grades 1, 2, and 3 were used in accordance with IS 650:1991. Expandable graphite of 99.99\% stated purity and particle size $\leq$ 300 $\mu$m was procured from Sigma-Aldrich. Chopped carbon fiber (3 mm length) used with 96\% of carbon content, Arrowtex advance naterials) was used to prepare the cement composite. Polycarboxylic ether based  Super-plasticizer (Auramix-300, Forsoc) was used as a water reduction and workability retention materials. According to Indian Standard (IS) code- 650:1991, Grade~1 sand consists of particles smaller than 2~mm and larger than 1~mm, Grade~2 sand contains particles smaller than 1~mm and larger than 0.5~mm, and Grade~3 sand contains particles smaller than 0.5~mm.\\
\begin{figure*}
\centering
  \includegraphics[width=0.8\linewidth]{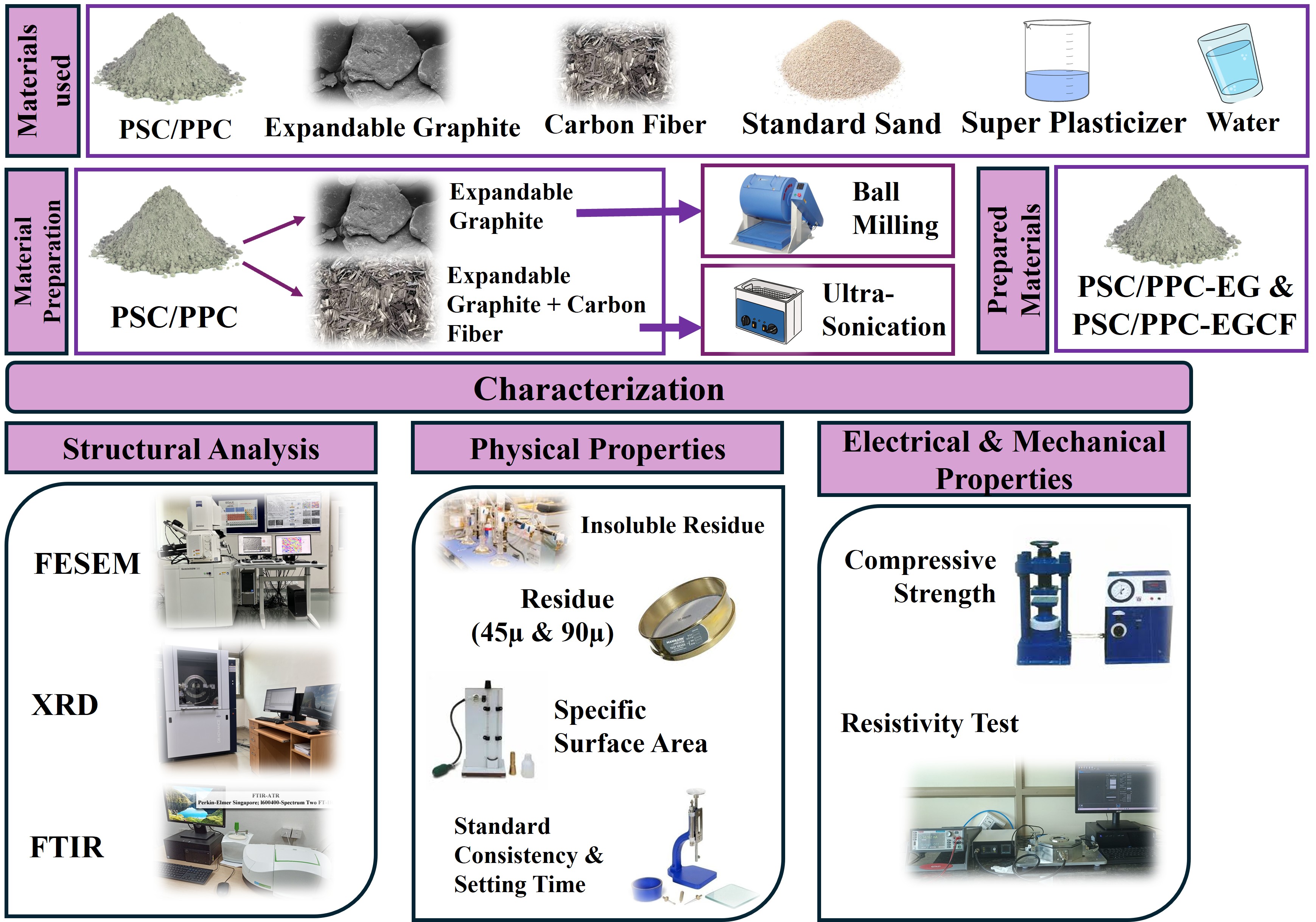}
  \caption{Schematic presentation of raw-material mixing, cement composite preparation, curing, and structural, physical, mechanical and electrical characterization.}
  \label{fig1}
\end{figure*}
\subsection{Preparation of Composite Materials}
PSC- and PPC-based mortar composites were prepared by incorporating expandable graphite at concentrations of 0, 0.5, 1.0, 1.5, 2.0, and 2.5 wt.\% relative to the cement mass. The corresponding PSC-based compositions were designated as ES0, ES0.5, ES1.0, ES1.5, ES2.0, and ES2.5, while the PPC-based compositions were designated as EP0, EP0.5, EP1.0, EP1.5, EP2.0, and EP2.5, respectively. For the hybrid composites, carbon fiber (CF) at a fixed concentration of 0.2 wt.\% and polycarboxylate-based superplasticizer (SP) at 0.5 wt.\% were incorporated alongside EG. The corresponding hybrid compositions were designated as ESx/CF0.2 and EPx/CF0.2, where x represents the EG concentration. Here, ES represents expandable graphite-added Portland slag cement, EP represents expandable graphite-added Portland pozzolana cement. The EG-containing cement mixtures were prepared by dry mixing using a low-speed ball-milling apparatus (Aimil, AIM441) operated at 30 rpm for 15 min. For the hybrid formulations, ultrasonication was additionally employed for 30 min to facilitate the dispersion of the conductive fillers~\cite{hao2025fabrication}. Mortar specimens were prepared using a standard cement-to-sand ratio of 1:3, as specified in IS 650:1991. Water was added according to the requirements of the corresponding physical-property standard consistency, initial and final setting times, and compressive strength. PPC/PSC-based composites cubes were casted with copper mesh inserted on both the sides in a silicon mould (4.064cm $\times$ 2.54cm $\times$ 1.52cm) for electrical resistivity measurement.  Fig.~\ref{fig1} shows the schematic diagram of the material preparation and testing procedure.\\
\subsection{Physical and Chemical Characterization Details}
The structural characterization of the PSC/PPC+EG and PSC/PPC+EG+CF mixtures was carried out using an X-ray diffractometer (Bruker D8 Advance A25) over a 2$\theta$ range of 5$^\circ$-60$^\circ$ with a step size of 0.01$^\circ$ using Cu-K$_\alpha$ ($\lambda$=1.5406 $\AA$). The surface morphology of the composites was investigated using field-emission scanning electron microscopy (FE-SEM, Carl ZEISS Gemini SEM 500). FTIR spectra were recorded over the range 400-4000cm$^{-1}$ (Thermo Fisher Scientific, FT-IR Spectrometer). The specific surface area (SSA) of PSC, PSC-EG composite, PPC, and PPC-EG composite was determined using a Blaine air-permeability apparatus. Fineness and residue were evaluated using 90~$\mu$m and 45~$\mu$m Indian standard sieves, respectively. A Vicat apparatus was used to determine the standard consistency, initial setting time, and final setting time of the mixed cement composites. Insoluble residue (IR) was measured while dissolving the composite mixture in hydrochloric acid (HCl). For compressive strength measurement, 70.6~mm cube specimens were cast and tested after curing time of 3, 7, and 28~days using a compression testing machine (CTM, ACTM-1000~kN). The compressive test measurement was repeated thrice and the average was calculated. Electrical resistivity ($\rho$) measurements for all the samples were performed using the two-probe method (Keithley SMU2450) across a temperature range from RT to 250$^{\circ}$C on a home-made sample holder. The resistivity ($\rho$) was found using the following equiation $\rho=\frac{R·A}{L}$, where $R$ is the measured resistance, $A$ is the cross-sectional area, and $L$ is the distance between the copper electrodes inserted during the casting of cement composites. The resistivity measurements were performed under different measurement conditions: (i) As-cured samples after 3 days, 7 days, and 28 days to explore the influence of filler concentration and curing age, (ii) temperature-dependent measurements were performed to understand the effect of heating and associated moisture evolution, and (iii) post-thermal treatment measurement to explore the effect of filler on the resistivity.\\ 
\section{Results and Discussion} 
\subsection{Structural Characterization}
\subsubsection{X-ray Diffraction Analysis}
\begin{figure*}
    \centering
    \includegraphics[width=0.9\linewidth]{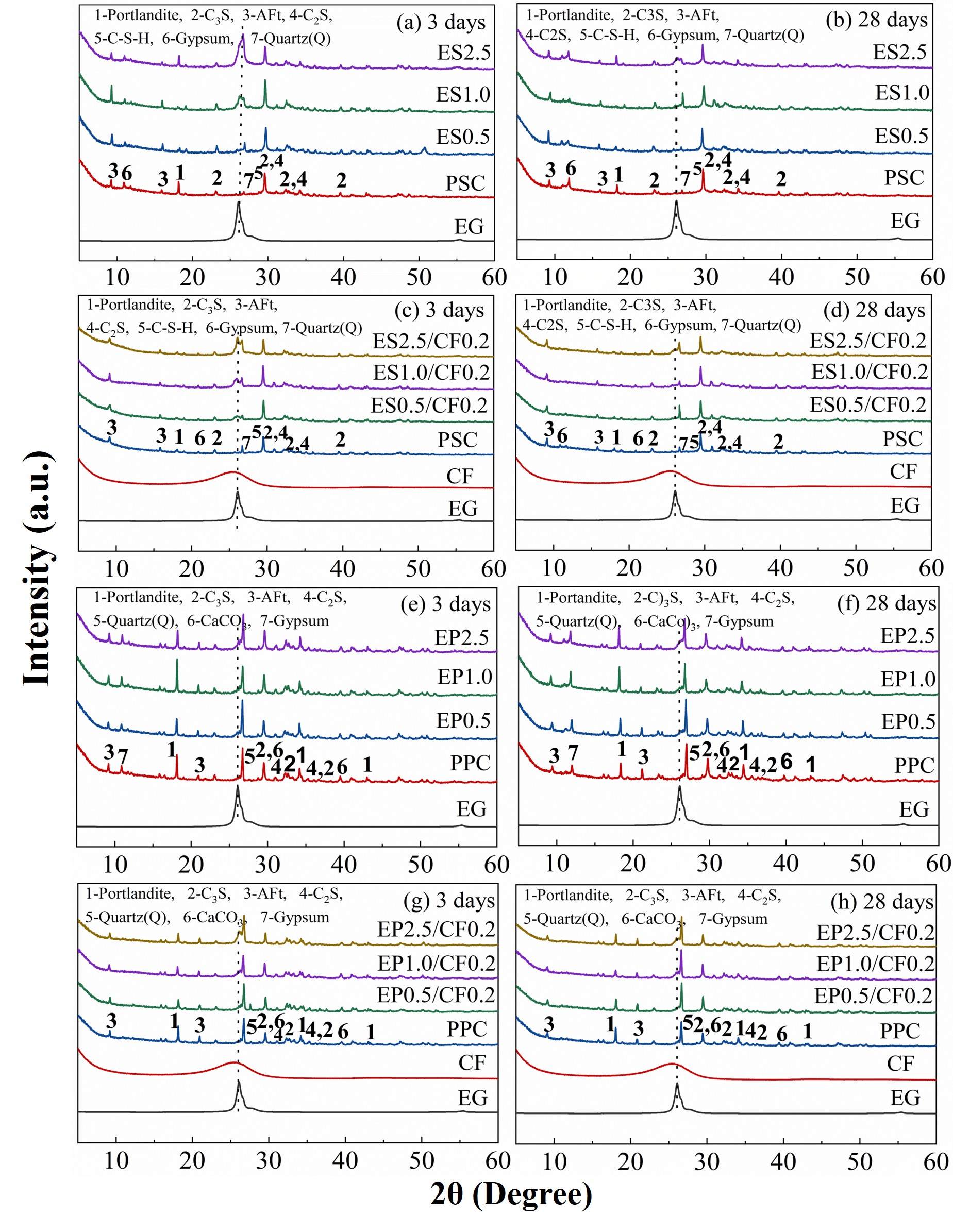}
    \caption{X-ray diffraction (XRD) pattern for PSC+EG composites after (a) 3 days (b) 28 days of curing. XRD pattern for PSC+EG+CF after (c) 3 days (d) 28 days of curing. XRD pattern for PPC+EG composites after (e) 3 days (f) 28 days of curing. XRD pattern for PPC+EG+CF after (g) 3 days (h) 28 days of curing. The XRD pattern for EG, CF, PPC and PSC also shown for reference.}
    \label{Fig2}
\end{figure*}

Fig.~\ref{Fig2} presents the X-ray diffraction (XRD) patterns of EG, CF, PSC/PPC, and the corresponding EG and EG/CF-incorporated cement composites cured at 3 and 28 days. The XRD patterns of PSC and PPC contain reflections associated with residual clinker phases, including alite (C$_3$S) and belite (C$_2$S), together with crystalline hydration and secondary phases such as portlandite (C-H), ettringite (AFt), gypsum, quartz (Q), and calcium carbonate (CaCO$_3$). The broad background contribution may also contain scattering from poorly crystalline C-S-H and amorphous slag- or fly-ash-derived phases. Among these phases, Alite contributes predominantly to early-age hydration and strength development, whereas the slower hydration of belite contributes more strongly at later ages~\cite{sun2023synthesis}.\\
\begin{figure*}
\centering
  \includegraphics[width=0.99\linewidth]{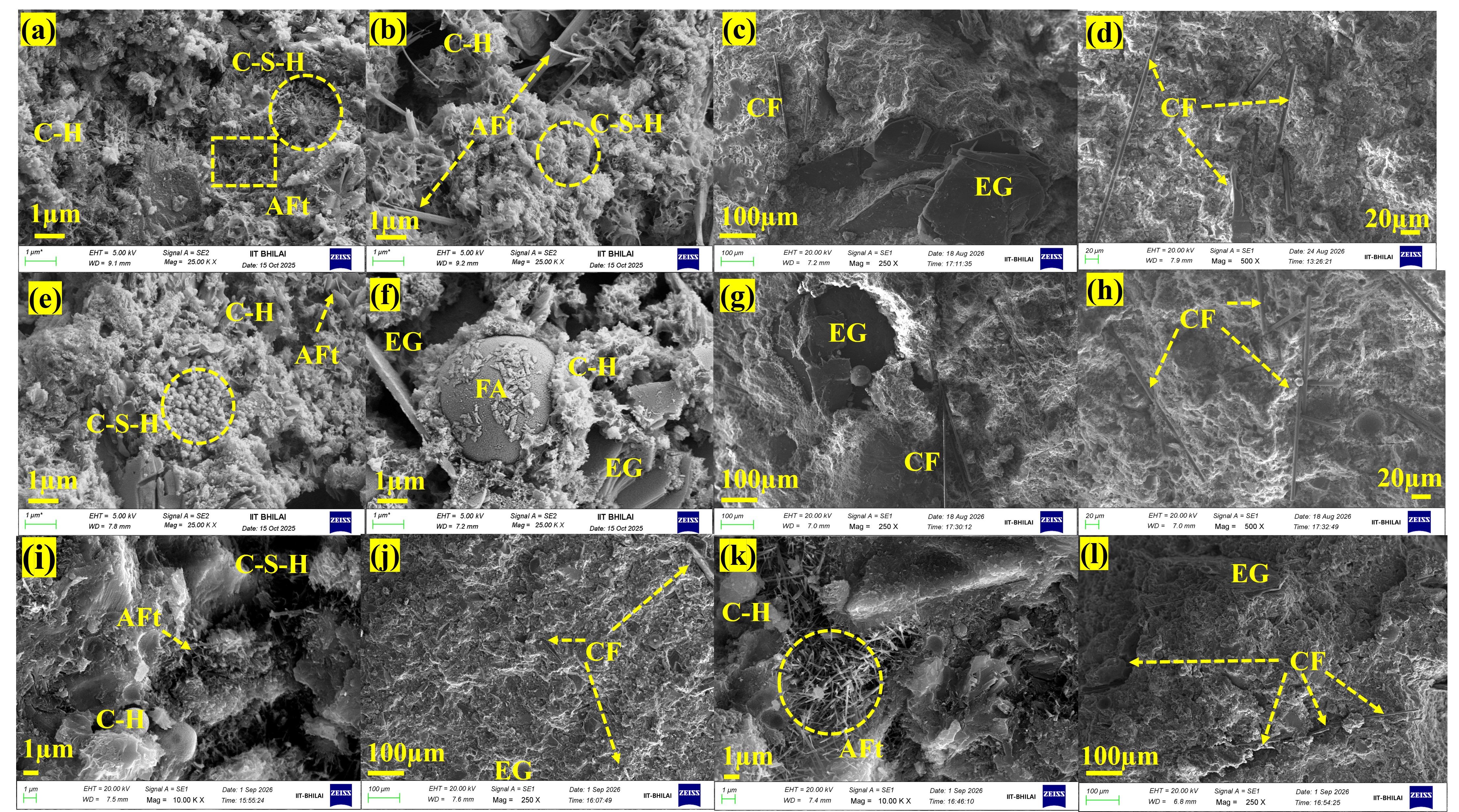}
  \caption{FESEM images of (a) PSC, (b) PSC+EG, (c-d) PSC+EG+CF, (e) PPC, (f) PPC+EG, (g-h) PPC+EG+CF, after 3 days curing. (i-j) PSC+EG+CF, (k-l) PPC+EG+CF, after 28 days curing. The lebels assigned to cementitious phases are based on characteristic morphology. FA:fly ash.}
  \label{fig3}
\end{figure*}
Expandable graphite (EG) exhibits a prominent diffraction peak at $2\theta = 26.5^\circ$, corresponding to the (002) plane of graphitic carbon, with an interlayer spacing of approximately 0.336~nm. The observed peak position is consistent with previous reports in the literature for graphitic materials~\cite{hou2020rapid}. Carbon fiber (CF) exhibits a broad and less intense diffraction humps at ~$2\theta = 25^\circ - 27^\circ$, which corresponds to the (002) plane of graphatic carbon \cite{wang2025unveiling}. Upon incorporation of EG into PSC and PPC matrices, the intensity of the graphitic peak progressively increases with increasing EG content. The intensity of the ettringite (AFt) peak (indicated as 3 in Fig.~\ref{Fig2}) increases after the incorporation of 0.5~wt.\% EG, as shown in Fig.~\ref{Fig2}. AFt is initially formed by the reaction of tricalcium aluminate (C$_3$A) with calcium sulfate in the presence of water and contributes to early hydration, setting, and development of the hydrated microstructure\cite{yang2025situ}. The remaining diffraction peaks of all samples remain nearly identical at the same curing time. The preservation of the major hydrated cement phases suggests that EG behaves predominantly as a physically incorporated carbonaceous filler within the detection limit of the XRD measurements\cite{wang2020electrical}. Similar observations have been reported by Lou \textit{et al.}, who demonstrated that graphite acts primarily as an inert conductive filler and does not significantly alter the hydration process of cementitious systems~\cite{luo2021effects,luo2023effect}.\\
The incorporation of EG and CF does not result in the appearance of additional well-resolved crystalline reaction products within the detection limits of the XRD measurements. The diffraction feature observed near 2$\theta$ = 26.5$^{\circ}$ is consistent with the (002) reflection of graphitic carbon. However, the contribution from quartz in the cementitious matrix may overlap with this reflection. Changes in the characteristic reflections of portlandite and other crystalline hydration products are observed with increasing curing age. The variation in portlandite intensity may be associated with the continued hydration of the cement phases and its consumption through secondary pozzolanic and slag-related reactions. These reactions can contribute to the formation of additional C-S-H-type phases during curing~\cite{fernandez2024mix,fernandez2026mix}.
\subsubsection{Microstructural Analysis}
The surface morphology of the PSC, PSC+EG and PSC+EG+CF composites shows a relatively compact texture as shown in Fig.~\ref{fig3}(a-d), with hydration products, particularly C-S-H, occupying much of the available pore volume. The presence of ground granulated blast-furnace slag promotes continued hydration and pore refinement, resulting in a more compact matrix. EG possesses a relatively smooth, plate-like morphology, and the proximity of neighbouring EG regions may facilitate the formation of conductive pathways within the matrix. In addition, the micrographs show needle-like, gel-like, and plate-like morphologies that are tentatively associated with ettringite (AFt), C-S-H-type hydrates, and calcium hydroxide (C-H), respectively, in agreement with the phase composition inferred from XRD. CF shows rod like structure (in Fig.~\ref{fig3}(c-d)). In contrast, PPC, PPC+EG, and PPC+EG+CF composites display a relatively heterogeneous microstructure owing to the presence of fly ash particles. However, the secondary pozzolanic reaction between fly ash and CH generates additional C--S--H gel during curing, contributing to matrix densification and long-term strength development, as illustrated in Fig.~\ref{fig3}(e-h).\\
Figs.~\ref{fig3}(i-j) and (k-l) presents the surface morphology for PSC+EG+CF and PPC+EG+CF, respectively after the 28 days of curing with addition of 0.5 wt.\% of SP. It was observed that the matrices becomes more densify due to additional formation of C-S-H gel after consuming the portlandite, with better dispersion of EG/CF (with addition of SP), where CF acts as a crack-bridging and conductive reinforcement, which may leads to enhance compressive strength and electrical conductivity and also reduces the agglomeration\cite{amirtharaj2026influence,zhao2026carbon}.\\
\subsubsection{Fourier Transform Infrared Spectroscopy Analysis}
\begin{figure*}
\centering
  \includegraphics[width=0.9\linewidth]{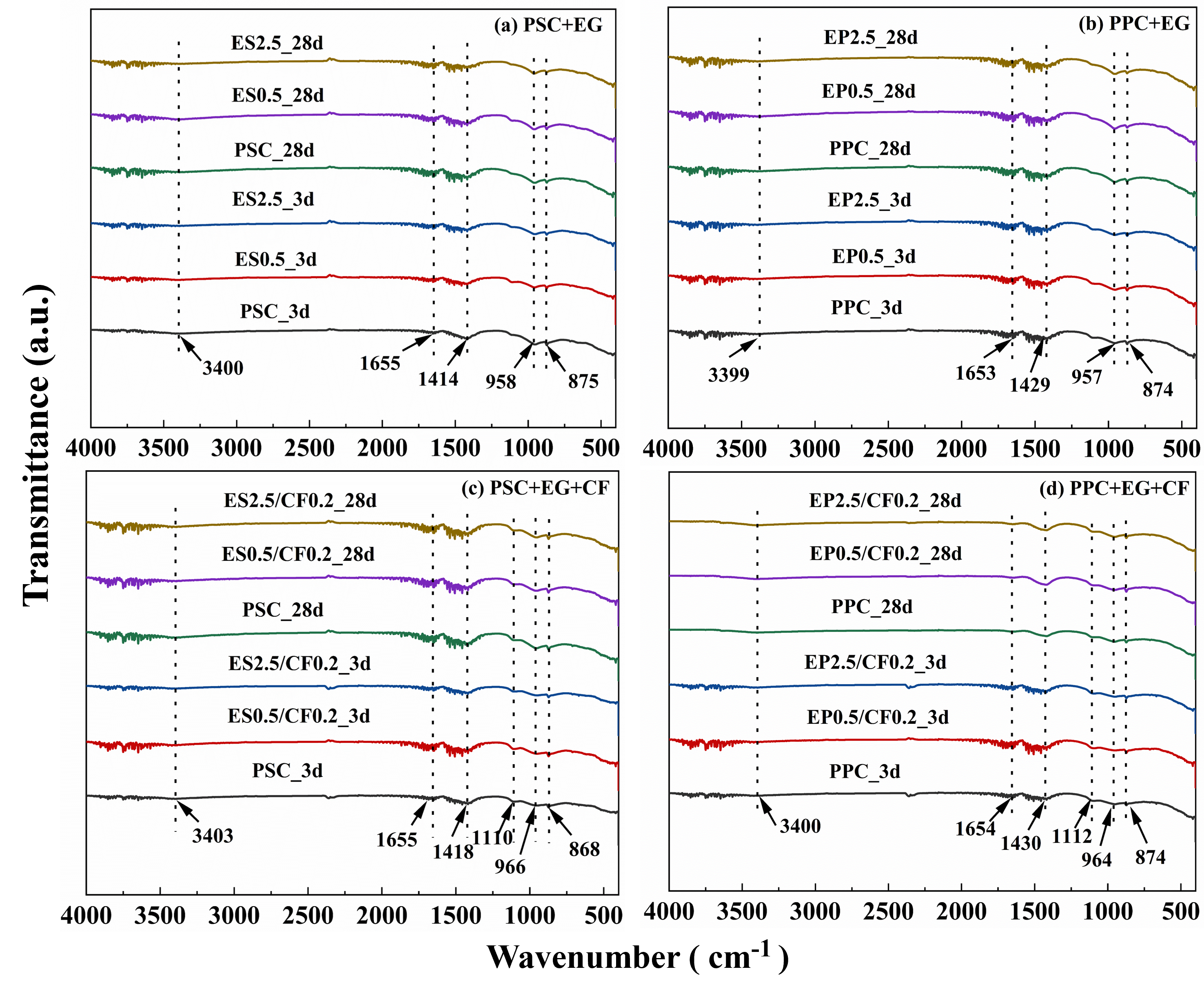}
  \caption{FTIR spectra of (a) PSC+EG composites (b) PPC+EG composites (c) PSC+EG+CF composites, and (d) PSC+EG+CF after 3 days and 28 days of curing.} 
  \label{fig4}
\end{figure*}
Figure~\ref{fig4} shows the FTIR spectra of PSC, PPC, and their EG-modified and EG/CF- modified composites at different curing time. The spectra exhibit characteristic bands associated with cement hydration products and graphitic carbon, as shown in table ~\ref{tab:FTIR_PSC_PPC_EGCF}. The band in the approximately 1580–1660 cm$^{-1}$ region is mainly associated with the bending vibration of molecularly adsorbed water, although a contribution from graphitic skeletal vibrations may also be present in the EG-containing specimens. The bands between 960 and 975 cm$^{-1}$ are assigned to Si–O stretching in calcium–silicate–hydrate-type phases, including C-S-H in the blended cement systems. The small change in the Si–O band position with curing age is consistent with continued evolution of the silicate-hydrate network, although changes in the Ca/Si ratio, Al incorporation, and overlapping contributions may also influence the observed position. The shift is more evident in PPC-based composites owing to secondary pozzolanic reactions between fly ash and calcium hydroxide, which generate additional C–S–H gel and contribute to matrix densification. The carbonate-related bands observed near 870--876 cm$^{-1}$ and 1415--1426 cm$^{-1}$ are attributed to carbonate vibrations and indicate the presence of CaCO$_3$-containing phases\cite{prakash2026expanded}. In PSC-based composites, the pronounced Si--O stretching bands suggest extensive hydration and slag activation. In PPC-based systems, similar bands indicate the formation of additional silicate hydrates through pozzolanic reactions involving fly ash. In PSC/PPC+EG+CF based composites, the presence of SP modifies the hydration mechanism owing to improved dispersion, that results in densification of cement composites and therefore leads to enhanced reaction thereby improving the formation of sulfate related vibration near 1110-1112 cm$^{-1}$, which is evident in Fig.~\ref{fig4}(c-d)\cite{YANG2026138381}. The FTIR results are consistent with the XRD and FESEM observations and support the continued evolution of the hydrated binder phases in the presence of EG.\\
\begin{table*}[htbp]
\centering
\caption{FTIR vibration mode and functional group for PSC/PPC+EG composites and PSC/PPC+EG+CF composites.}
\label{tab:FTIR_PSC_PPC_EGCF}
\begin{tabular}{cccccccc}
\hline
Wavenumber (cm$^{-1}$) & Functional and Vibration mode & Phase assignment & Reference  \\
\hline
870-880   & C-O bending  & Carbonate (CaCO$_3$ & \cite{yusra2024ftir}\\
950-970 & Si-O stretching vibrations  & C-S-H gel & \cite{nari2021comparative,khan2023multiscale,yusra2024ftir},  \\
1110-1112 & SO$_4$ asmmetric strenching  & Gypsum, Ettringite & \cite{yusra2024ftir}\\
1420-1475 & C-O stretching  & Carbonate & \cite{yusra2024ftir}\\
1640-1660 & H-O-H bending  & absorbed water & \cite{khan2023multiscale} \\
3990-4410 & O-H strentching  & hydroxyl group & \cite{khan2023multiscale} \\
\hline
\end{tabular}
\end{table*}
\subsection{Physical Properties of PSC/PPC-EG Composites}
\begin{table*}[htbp]
\centering
\caption{Physical properties of PSC, PPC, and their expandable-graphite-containing blends.}
\label{tab:physical_properties_sustainable_cement}
\begin{tabular}{cccccccc}
\hline
Cement type & Insoluble residue & Residue, & Residue, & SSA & NC & IST & FST \\
     & (\%) & 45~$\mu$m (\%) & 90~$\mu$m (\%) & (m$^2$~kg$^{-1}$) & (\%) & (min) & (min) \\
\hline
PSC   & 1.54  & 16.80 & 1.50 & 355 & 25.00 & 185 & 265 \\
ES0.5 & 1.43  & 19.80 & 1.65 & 352 & 25.50 & 195 & 275 \\
ES1.0 & 1.70  & 15.60 & 1.42 & 464 & 25.00 & 180 & 265 \\
ES1.5 & 2.49  & 18.24 & 1.64 & 439 & 25.00 & 175 & 260 \\
ES2.0 & 2.51  & 18.56 & 1.68 & 444 & 25.00 & 180 & 265 \\
ES2.5 & 2.56  & 19.52 & 1.75 & 449 & 25.00 & 170 & 255 \\
PPC   & 31.65 & 17.63 & 1.85 & 372 & 29.00 & 175 & 255 \\
EP0.5 & 36.55 & 18.05 & 1.76 & 377 & 29.50 & 180 & 260 \\
EP1.0 & 36.02 & 18.64 & 1.96 & 374 & 29.50 & 175 & 255 \\
EP1.5 & 36.55 & 18.74 & 1.89 & 379 & 29.75 & 170 & 250 \\
EP2.0 & 36.08 & 18.46 & 1.39 & 372 & 30.00 & 165 & 255 \\
EP2.5 & 31.30 & 16.92 & 1.49 & 439 & 30.50 & 175 & 255 \\
\hline
\end{tabular}
\end{table*}
The physical characteristics of PSC, PPC, and EG-modified cement composites are summarized in Table~\ref{tab:physical_properties_sustainable_cement}. Insoluble residue (IR) refers to the fraction of cementitious material that does not dissolve in hydrochloric acid (HCl) during testing. In blended cements, it includes deliberately incorporated acid-insoluble constituents such as fly ash and graphite and should not be interpreted solely as an impurity fraction. As per IS 269:2015, the maximum permissible IR value for OPC of 33, 43, and 53 grades is $\leq$5\%. Similarly, for PSC, the IR value is generally expected to be in the range of $\leq$4--5\%~. However, the IR value of PPC may vary depending on amount of fly ash used and is calculated using the following expression:
\begin{equation}
IR (PPC) = x+\frac{[4.0\times (100-x)]}{100}
\end{equation}
where \textit{x} is the percentage of fly ash in PPC. In PPC, $\sim$35\% of fly ash is used and hence as per the above equation, the IR value should not exceed 37.6\%. The IR values obtained in the present study for PPC+EG composites satisfy the requirement as per the IS 1489 (part-1): 2015. In PSC+EG composites, the incorporation of 0.5~wt.\% EG (ES0.5) reduced the IR value to 1.43\%, indicating a lower impurity content compared with the pristine composite. However, a gradual increase in IR was observed with further increases in the EG content. Nevertheless, all measured IR values remained within the permissible limits. Kiattikomol \textit{et al.} reported that IR values below 1.5\% do not significantly influence the mechanical strength or setting characteristics of cementitious materials~\cite{kiattikomol2000effect}.\\
The residue on the 45~$\mu$m sieve is used to assess the fineness of cement, which strongly influences the hydration process. As per BIS standards, the typical residue values for OPC, PSC, and PPC are about 20--30\%, 10--20\%, and 15--25\%, respectively. The 90~$\mu$m IS sieve test is also used to evaluate the adequacy of the fineness of the cement for hydration and strength development. As per IS 4031-Part 1, the residue retained on the 90~$\mu$m sieve for OPC, PSC, and PPC should not exceed 10\%. The fineness values of all the cement composites are within the permissible limits specified by the relevant IS standards, indicating that EG incorporation does not adversely affect the processability of cement.\\
The specific surface area (SSA) represents the fineness of cement particles in terms of surface area per unit mass (m$^2$~kg$^{-1}$). As per IS 4031-Part 2, the minimum SSA requirement is generally 225~m$^2$~kg$^{-1}$ for OPC and PSC, and 300~m$^2$~kg$^{-1}$ for PPC~\cite{is2013methods}. The SSA was calculated using Eq.~\ref{eq:ssa}:
\begin{equation}
SSA = k.\sqrt{t}
\label{eq:ssa}
\end{equation}
where $k$ is the calibrated constant of the apparatus and $t$ is the measured time in seconds required for air to pass through the cement bed between the specified manometer marks.\\
The Blaine-derived specific surface area varied non-monotonically with EG addition. The PSC series showed a marked increase from ES1.0 onward, whereas the PPC series remained close to the parent value up to EP2.0 and increased for EP2.5. Because the Blaine method is sensitive to particle shape, density, and air permeability, these values should be regarded as apparent fineness rather than the true surface area of the graphite-containing powders. The normal consistency of the PSC and ES samples was achieved with approximately 118~mL of water, whereas PPC and EP samples required about 120 and 118~mL of water, respectively. The initial and final setting times are also listed in Table~\ref{tab:physical_properties_sustainable_cement}. The addition of EG causes only moderate variation in setting behavior, indicating that EG does not drastically change the setting characteristics of both PSC- and PPC-based systems.\\
Normal consistency, the water fraction needed to obtain a paste of standard consistency is also shown in Table~\ref{tab:physical_properties_sustainable_cement}. After determining the required water content, the initial and final setting times are measured. The initial setting time (IST) denotes the period from water addition until the paste first begins to lose plasticity, whereas final setting time (FST) corresponds to the point at which plasticity is lost and adequate rigidity is attained is also shown in Table~\ref{tab:physical_properties_sustainable_cement}. As per IS 4031-Part 4:1988, IST should not be less than 30~min, while the FST should not exceed 600~min. IST and FST exhibited moderate variations with EG content but remained within the permissible limits prescribed by IS~455:2015 and IS~1489 (Part~1):2015 for PSC and PPC, respectively. Only marginal variations in normal consistency are observed following EG incorporation. PSC-based composites required approximately 25\% water to achieve standard consistency, whereas PPC-based composites required approximately 29--30.5\%, reflecting the higher water demand associated with fly ash-containing binders. These observations indicate that EG does not significantly interfere with the cement hydration process and maintains acceptable setting characteristics for practical construction applications.\\
\subsection{Compressive Strength}
\begin{figure*}
    \centering
    \includegraphics[width=0.9\linewidth]{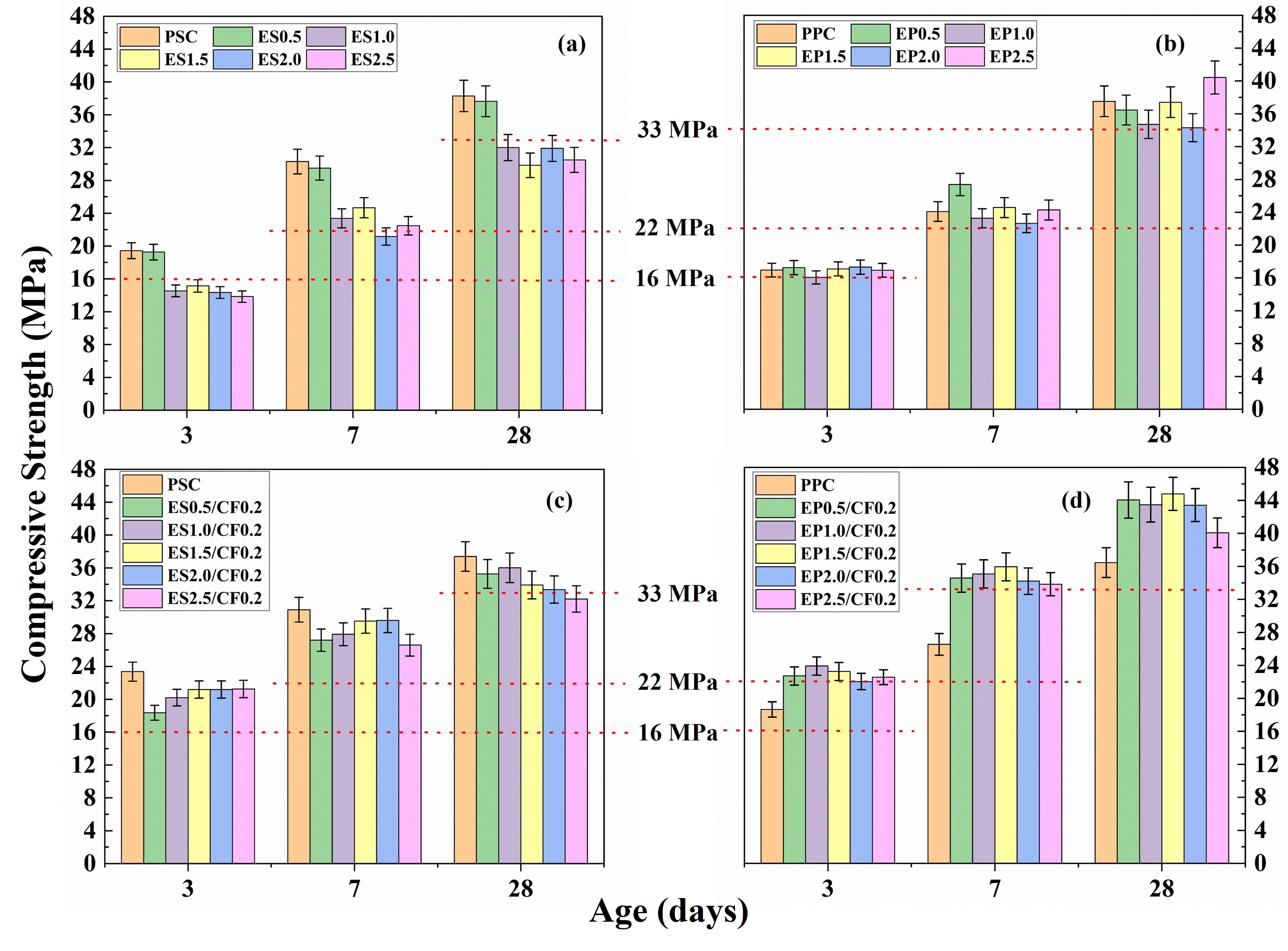}
    \caption{Compressive strength after 3, 7, and 28 days of curing for (a) PSC and PSC+EG, (b) PPC and PPC+EG, (c) PSC+EG+CF, and (d) PPC+CF+EG mortars. Dashed lines indicate the minimum strength requirements (33, 22, and 16 MPa) specified in IS 455:2015 and IS 1489 (Part 1):2015.}
    \label{fig5}
\end{figure*}
The compressive strength evolution of PSC, PSC+EG, PSC+EF+CF and PPC, PPC+EG, PPC+EG+CF composites is shown in Fig.~\ref{fig5}(a-d). The dotted line shows the minimum compressive strength required after 3, 7, and 28 days of curing as per the Indian standard code, IS 455:2015 and IS 1489 (part 1):2015. In PSC-based composites, ES0.5 retained a compressive strength of 37.64 MPa, representing only a 1.2\% decrease relative to pristine PSC (38.10 MPa). Higher EG loading progressively reduces strength: ES1.0, ES1.5, ES2.0, and ES2.5 exhibited cumulative decrease of 8.0, 13.5, 20.2 and 26.7\%, respectively, relative to pristine PSC~\cite{sever2013electrical}. The decrease is plausibly associated with the smooth, plate-like graphite surface, limited interfacial bonding, and the introduction of mechanically weak graphite-rich regions that reduce efficient stress transfer through the hydrated matrix~\cite{wang2024electrical}.\\
In contrast to the PPC-based system, the PPC+EG composites exhibit a non-monotonic dependence of compressive strength on EG concentration. The pristine PPC mortar exhibited a 28-day compressive strength of 37.52 MPa, while the EP2.5 composition reached 40.42 MPa. The higher strength observed for EP2.5 suggests that the mechanical response of EG-containing mortars is strongly dependent on the cementitious binder composition. The presence of fly ash in PPC can contribute to secondary pozzolanic reactions during curing, which may influence the development of the hydrated matrix and the interaction between the binder and incorporated fillers~\cite{sun2021effect}.\\
%
The maximum content of additives/fillers and the nature of cement can significantly influence the mechanical performance of cement composites. Wang \textit{et al.} investigated the effect of EG on cement composites and reported that the incorporation of 1.5~wt.\% EG enhanced the compressive strength by 4.7\%, 5.3\%, 4.4\%, and 6.3\% after 7, 14, 21, and 28 days of curing, respectively. However, further increase in EG content reduced the compressive strength while enhancing the electrical conductivity of P.O-42.5 grade cement composites~\cite{wang2024electrical}. Lou \textit{et al.} reported that compressive strength decreases with increasing graphite powder content due to poor dispersion and increased graphite agglomeration, which induces micro-defects within the cement matrix of both OPC and alkali-activated fly ash/slag systems~\cite{luo2023effect}.\\
The compressive-strength evolution of the EG+CF+SP hybrid composites is presented in Fig.~\ref{fig5}(c) and Fig.~\ref{fig5}(d) for PSC and PPC, respectively. The incorporation of CF (0.2 wt.\%) and SP (0.5 wt.\%) alongside EG modifies the mechanical response of both cement systems, although the extent of the modification depends on the EG concentration and binder composition. For the PSC-based hybrid composites, the 28-day compressive strength varies from 32.21 to 36.01 MPa. ES1.0/CF0.2 exhibits the highest strength within this hybrid series, reaching 36.01 MPa, while ES2.5/CF0.2 exhibits a lower strength of 32.21 MPa. Compared with the corresponding EG-only compositions, the hybrid formulation provides improved strength retention at selected EG concentrations. For example, the compressive strength of ES1.5 increases from 29.84 MPa in the EG-only system to 33.91 MPa in the corresponding hybrid composite. This improved retention is attributed to the crack-bridging action of the chopped carbon fibers, which arrest microcrack propagation, together with the super-plasticizer, which lowers effective water demand and improves EG dispersion and interfacial packing.\\
The PPC-based hybrid composites exhibit a more pronounced enhancement in compressive strength relative to pristine PPC. The 28-day compressive strength of the hybrid compositions varies between 40.08 and 44.79 MPa, with EP1.5/CF0.2 exhibiting the highest value of 44.79 MPa. The improved mechanical performance of these formulations may be associated with the interaction between the carbonaceous fillers and the hydrated cement matrix, together with the influence of super-plasticizer on mixture processing.\\
\subsection{Electrical Resistivity behavior}
\begin{figure}
    \centering
    \includegraphics[width=0.99\linewidth]{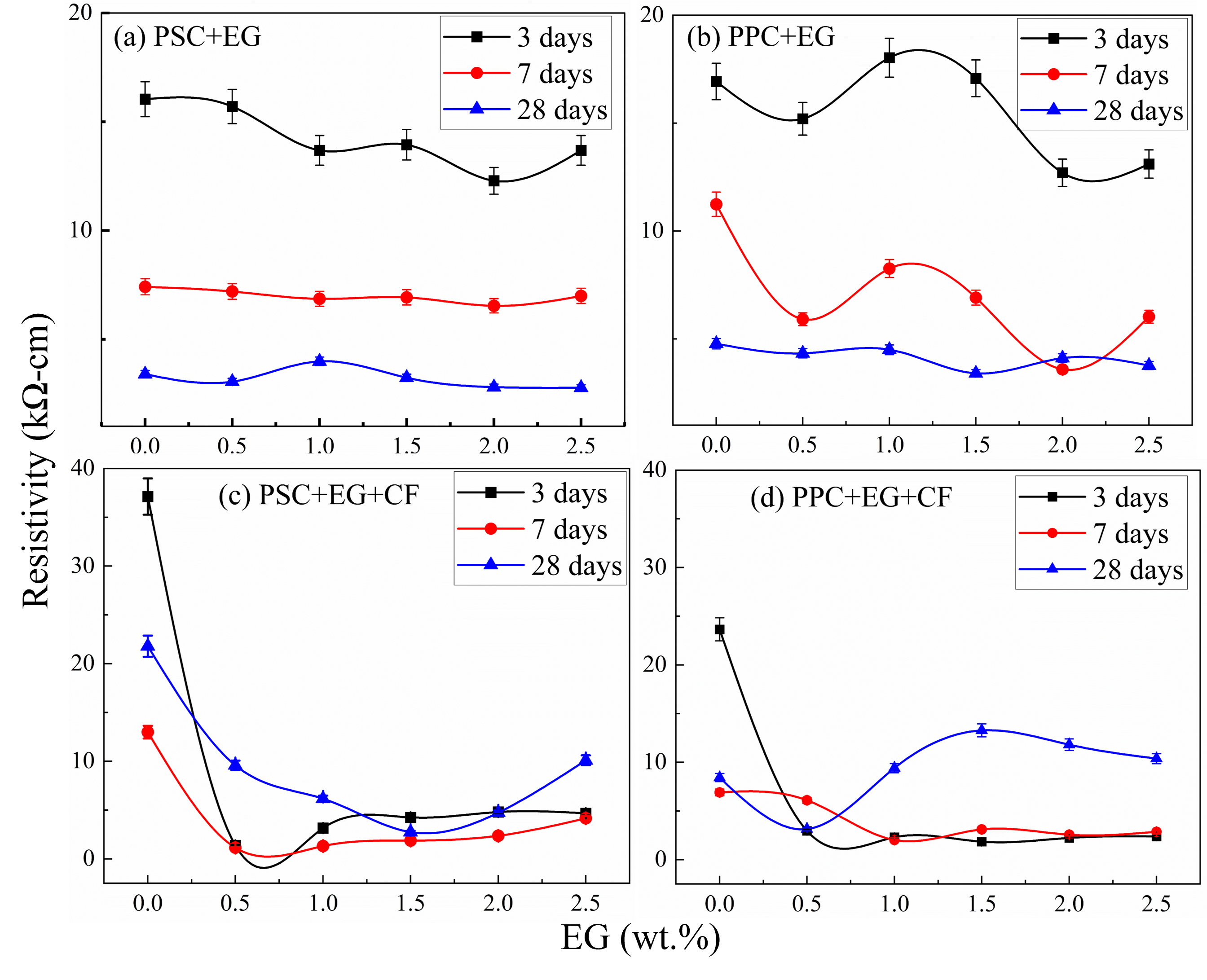}
    \caption{Electrical resistivity of (a) PSC+EG composites, (b) PPC+EG composites, (c) PSC+EG+CF composites and (d) PPC+EG+CF composites after 3, 7, and 28 days of curing.}
    \label{fig6}
\end{figure}

The electrical resistivity ($\rho$) of PSC+EG and PPC+EG composites after 3, 7 and 28 days of curing is presented in Fig.~\ref{fig6}(a-b). The incorporation of EG influences the electrical response of both PSC/PPC+EG composites due to the formation of conductive carbon networks. The PSC sample after 3 days of curing shows a resistivity value of $\sim$16k$\Omega\cdot$cm and it changes to $\sim$15.5k$\Omega\cdot$cm (ES0.5), $\sim$13.9k$\Omega\cdot$cm (ES1.5) and 12.2k$\Omega\cdot$cm (ES2.0). A similar reduction in electrical resistivity is also observed with increasing curing time. After 28 days of curing, $\rho$ for PSC decreases from $\sim$16k$\Omega\cdot$cm to $\sim$3.3k$\Omega\cdot$cm, whereas the ES0.5 decreases from $\sim$ 15.5k$\Omega\cdot$cm to $\sim$3k$\Omega\cdot$cm. The decrease in $\rho$ with curing time may be attributed to the evolution of a dense microstructure with hydration as observed from FESEM analysis. Furthermore, the pore structure, including pore size and pore distribution, strongly influences the electrical resistivity of cementitious materials. Lou \textit{et al.} reported that pore structure influences electrical transport by modifying pore-solution continuity, moisture retention, and the separation between conductive particles. Depending on the dominant transport mechanism, pore refinement may either reduce ionic continuity or improve graphite contact through matrix shrinkage and densification~\cite{luo2023effect}. As evident from the microstructural morphology shown in Figs.~\ref{fig3}(b-d), EG possesses a relatively smooth surface, which may weaken the interfacial bonding between the graphite particles and the cement matrix. At the same time, the formation of interconnected EG--EG conductive pathways facilitates charge transport through the composite. Sever \textit{et al.} reported that the smooth surface of EG can reduce mechanical performance due to weak interfacial adhesion and the formation of localized weak zones within the composite, while simultaneously reducing $\rho$ with increasing EG content~\cite{sever2013electrical}. Among these compositions, ES0.5 is considered the most favourable composition because it shows a substantial reduction in resistivity while maintaining compressive strength above the minimum requirement specified by IS~455:2015.\\
\begin{figure}
    \centering
    \includegraphics[width=0.99\linewidth]{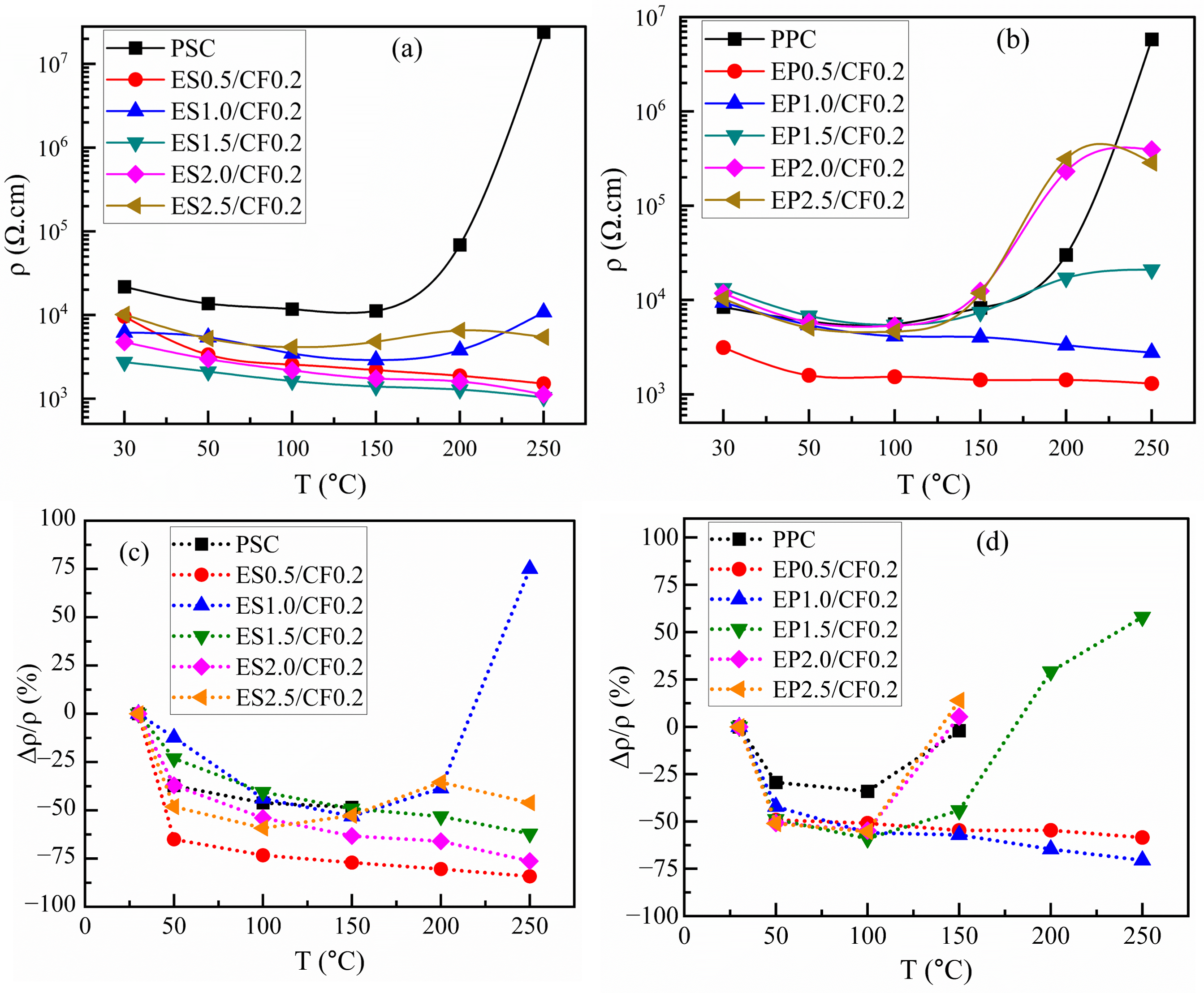}
    \caption{Temperature dependent electrical resistivity for (a) PSC+EG+CF, (b) PPC+EG+CF after 28 days of curing.}
    \label{fig8}
\end{figure}
The PPC-based system exhibits a non-monotonic resistivity response at the age of 3 days, 7 days and 28 days of curing. At 3 days of curing, pristine PPC exhibited a resistivity of 17k$\Omega\cdot$cm, which reduces to 15k$\Omega\cdot$cm (EP0.5) and then reduces to 18k$\Omega\cdot$cm (EP1.5), and further decreases to 13k$\Omega\cdot$cm (EP2.5). After 7 days of curing, the resistivity of PPC is $\sim$11.2k$\Omega\cdot$cm, which is more than 30\% decrease with curing and is also found to decrease with EG concentration. This behavior suggests that conductive network formation is strongly dependent on EG dispersion and connectivity. At low concentrations, isolated EG particles may disrupt conduction pathways without forming an effective electronic network~\cite{wu2023construction}. The lower resistivity at higher EG contents is consistent with increased particle connectivity and the possible approach toward a percolation-like conductive regime. Overall, the non-monotonic PPC response indicates that graphite concentration alone does not determine resistivity; local dispersion, particle contact, moisture conditions, and binder microstructure may also contribute.\\
Figure~\ref{fig6}(c-d) presents the change in $\rho$ as a function of EG loading for different curing times for samples added with SP and CF (0.2 wt\%). It is observed that the PSC with SP without EG and CF contents show higher resistivity ($\sim$ 38 k$\Omega\cdot$cm) compared to only PSC sample. However, the addition of 0.2~wt.\% CF alongside EG produced a good reduction in $\rho$ compared to EG alone (Fig.~\ref{fig6}b). Similar behavior is observed in PPC+EG+CF samples. The substantial reduction in $\rho$ following the incorporation of the hybrid filler incorporation suggests that the electrical response is governed not only by the concentration of graphite but also by the connectivity of the conducting regions within the cement matrix. In EG-only composites, graphite particles may remain electrically isolated or form discontinuous conductive regions at relatively low filler concentrations. The incorporation of CF introduces elongated conductive elements that may connect spatially separated graphite-containing regions, thereby facilitating electrical transport across the cementitious matrix. This interpretation is consistent with the lower resistivity observed for several EG+CF hybrid compositions relative to the corresponding EG-only samples. Nevertheless, the measured resistivity also depends on curing age, moisture conditions, and the electrical properties of the surrounding hydrated matrix.\\
Figure~\ref{fig8}(a-b) shows the temperature-dependent resistivity ($\rho$) of PSC/PPC+EG and PSC/PPC+EG+CF composites after 28 days of curing. $\rho$ exhibits a pronounced dependence on both temperature and conductive-filler composition. For the pristine cement specimens, $\rho$ changes substantially at elevated temperatures, whereas several EG+CF-containing compositions exhibit a comparatively smaller variation over the investigated temperature range. The temperature-dependent response may arise from the combined influence of charge transport through the hydrated cement matrix and electrical conduction through the carbonaceous filler network. At relatively low temperatures, changes in ionic mobility within the pore solution and thermally assisted transport between neighboring conductive regions may contribute to the measured resistivity variation. As the temperature increases, the progressive removal of physically retained moisture can reduce the contribution of pore-solution conduction and alter electrical contact between the conductive fillers. For both binder systems, resistivity decreased between 30 and 150$^\circ$C for most of the samples. This behavior may arise from enhanced ionic mobility in the pore solution together with thermally assisted charge transfer between neighbouring EG particles. Above 150~$^\circ$C, few composites exhibited a marked increase in $\rho$, which may be attributed primarily to the loss of free and physically adsorbed water, which reduces pore-solution conductivity and alters interfacial contact within the composite. The comparatively smaller resistivity variation observed in selected hybrid compositions is consistent with an increased contribution from the carbonaceous conductive network. 
\begin{figure}
    \centering
    \includegraphics[width=0.99\linewidth]{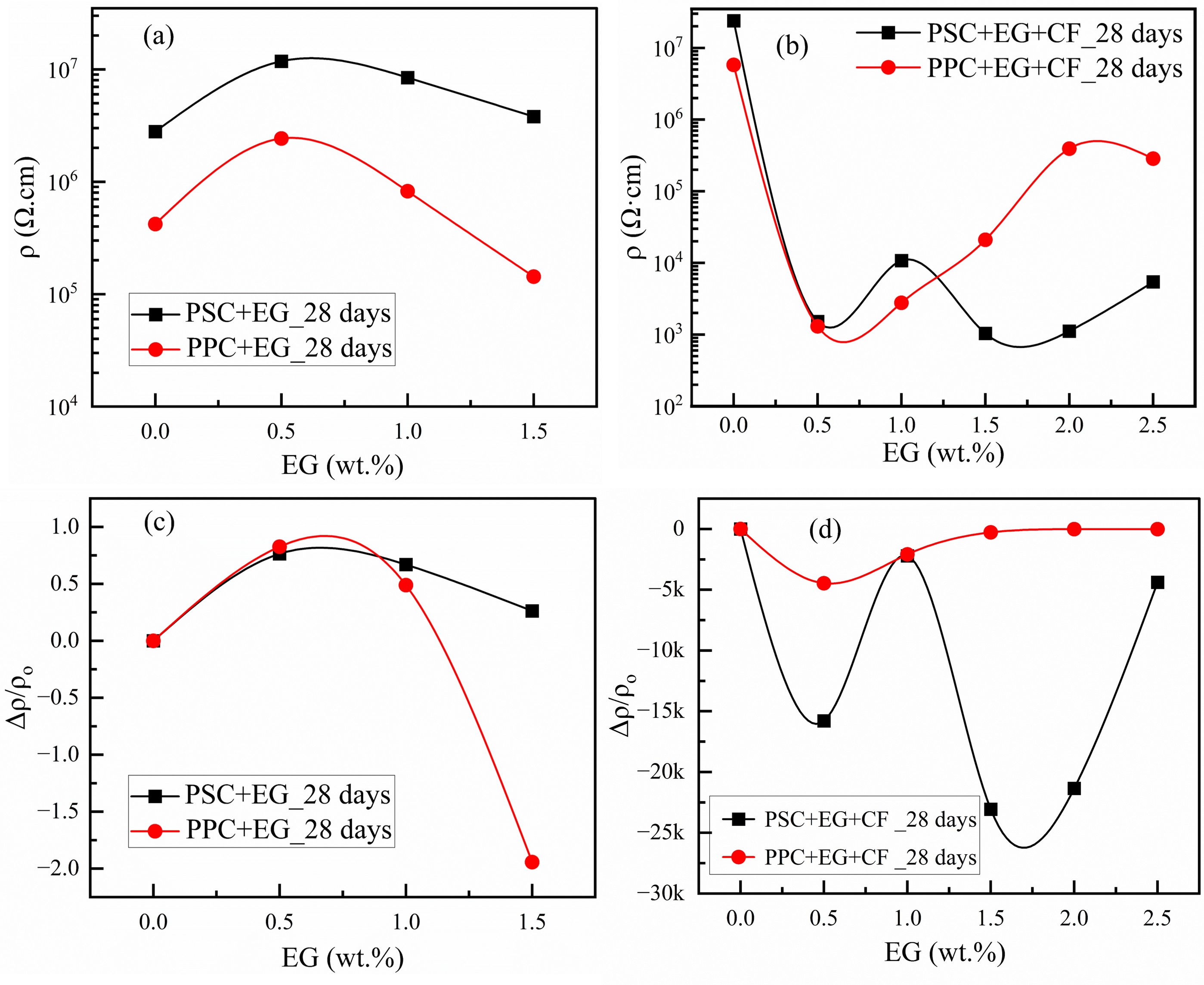}
    \caption{Electrical resistivity for (a) PSC/PPC+EG, (b) PSC/PPC+EG+CF and  Fractional change in (c) PSC+EG and PPC+EG, (d) PSC+EG+CF and PPC+EG+CF after 28 days of curing. The samples were completely dried in hot air oven at 250$^{\circ}$C after curing.}
    \label{fig7}
\end{figure}
Further, the fractional change in resistivity ($\Delta\rho$/$\rho$) for PSC/PPC+EG composites with EG loading is calculated using the following expression
\begin{equation}
   \Delta\rho/\rho (\%)=\frac{\rho_{final}-\rho_{initial}}{\rho_{initial}}\times 100
\end{equation}
The fractional changes in resistivity (FCR), defined as FCR=($\Delta\rho/\rho$(\%), as a function of Temperature for PSC/PPC+EG+CF is shown in Fig.~\ref{fig8}(c-d). In PSC+EG+CF composite, FCR increases with rise in temperature for almost every composition except ES1.0/CF0.2. The FCR value in PPC+EG+CF system is maximum for ES0.5/CF0.2 ($\sim$84.0\%) over a temperature range from 30$^{\circ}$C- 250$^{\circ}$C and in PPC+EG+CF system, a maximum FCR of $\sim$64.0\% (EP1.0/CF0.2) is observed.\\
To further investigate the influence of moisture and thermal conditioning on electrical transport, the electrical resistivity measurements were performed on the composites after heat treatment at 250$^{\circ}$C. Change in $\rho$ as a function of EG concentration, as presented in Fig.~\ref{fig7}(a-b). PSC-PPC/EG composites show a $\rho \sim$10$^6$-10$^7$ $\Omega\cdot$cm; interestingly the resistivity first increases with EG loading and then decreases slightly (Fig.~\ref{fig7}(a-b)). This suggests that moisture plays a vital role in the reduction of $\rho$ in PPC/PSC-EG composites. The addition of SP in PPC-PSC composites increases the resistivity of pristine sample ($\sim$10$^6$-10$^7$$\Omega\cdot$cm); however the addition of 0.2 wt.\% of CF dramatically reduces $\rho$. For example, ES0.5/CF0.2 and EP0.5/CF0.2 exhibited resistivity values that were 3--4 orders of magnitude lower than their EG-only counterparts. This huge reduction in $\rho$ may be attributed to the fact that CF, being highly conductive and having a high aspect ratio, bridge adjacent EG particles and create long-range conductive pathways that span the mortar matrix. This bridging effect effectively lowers the percolation threshold and establishes a more robust electronic network, even at low EG loadings.\\
The fractional-change for these samples (Fig.~\ref{fig7}(c--d)) confirms that the EG--CF hybrid compositions exhibit systematic and substantial resistivity reductions relative to pristine cement. The EG$+$CF hybrid system, therefore, functions synergistically: EG provides a high-surface-area conductive filler, while CF acts as a conductive bridge, and SP ensures uniform dispersion by preventing filler agglomeration. This combination achieves a favorable balance between electrical conductivity and mechanical integrity. In PSC+EG composites shown in Fig~\ref{fig7}(c), the maximum changes in fractional resistivity with EG loading were recorded $\sim$0.76 (ES0.5) times as compared to pristine composites, and in the case of PPC+EG+CF composites system, $\sim$2.0 (EP1.5) times changes were recorded. However, after adding 0.2 wt.\% of CF with SP, it results in significant changes in $\rho$. In PSC+EG+CF system, up to 23k (ES1.5/CF0.2) times change and in PPC+EG+CF system $\sim$5k (EP0.5/CF0.2) times change are observed.\\
%
    %
%
%
%
The variation in electrical resistivity ($\rho$) as a function of applied compressive load was investigated for PSC- and PPC-based cementitious composites incorporating EG and CF, as shown in Fig.~\ref{fig9}(a--b). Three representative composite specimens were selected to evaluate their piezoresistive response under mechanical loading. A relative change in resistivity of approximately 3\% and 3.5\% was observed for the PSC- and PPC-based composites, respectively, even at relatively low applied loads of approximately 40--44~N. These results demonstrate the sensitivity of the developed composites to small mechanical loads, indicating their potential applicability in self-sensing cementitious systems. Previous studies have demonstrated the piezoresistive behavior of cementitious composites containing different conductive fillers under substantially higher mechanical loads. Liu et al.~\cite{liu2022improving} investigated P.O 42.5-grade cement composites incorporating nano-carbon black and nickel nanofibers at filler concentrations of 1.0 and 2.0~wt\%. Under cyclic compressive loading of up to 100~kN, the composites exhibited fractional changes in resistivity (FCR) of 4.36--4.85\% and 12.69--13.88\% at filler concentrations of 1.0 and 2.0~wt\%, respectively. Similarly, Xing et al.~\cite{xing2024piezoresistive} investigated the piezoresistive response of cementitious composites containing 0.2--0.4\% carbon nanotubes (CNTs) under monotonic and cyclic loading conditions. An FCR of 24.13\% was reported for the composite containing 0.4\% CNTs under monotonic loading, whereas values of 6.89\% and 10.95\% were obtained for composites containing 0.3\% and 0.4\% CNTs, respectively, under cyclic loading. The piezoresistive response of conductive cementitious composites is generally governed by changes in the conductive network, including variations in interparticle contact resistance and electron tunneling between neighboring conductive fillers~\cite{xing2024piezoresistive}. Under compressive loading, the reduction in interparticle separation can facilitate the formation of additional conductive pathways and enhance electron tunneling, thereby modifying $\rho$. Conversely, the development of microcracks at higher loads may disrupt the conductive network and increase the electrical resistance. In the present PSC- and PPC-based composites, the incorporation of EG and CF is expected to facilitate the formation of interconnected conductive pathways whose electrical response is sensitive to mechanical deformation. The appreciable resistivity changes observed at relatively low applied loads suggest that the developed composites may be suitable for low-load sensing applications.\\
\begin{figure}
    \centering
    \includegraphics[width=0.99\linewidth]{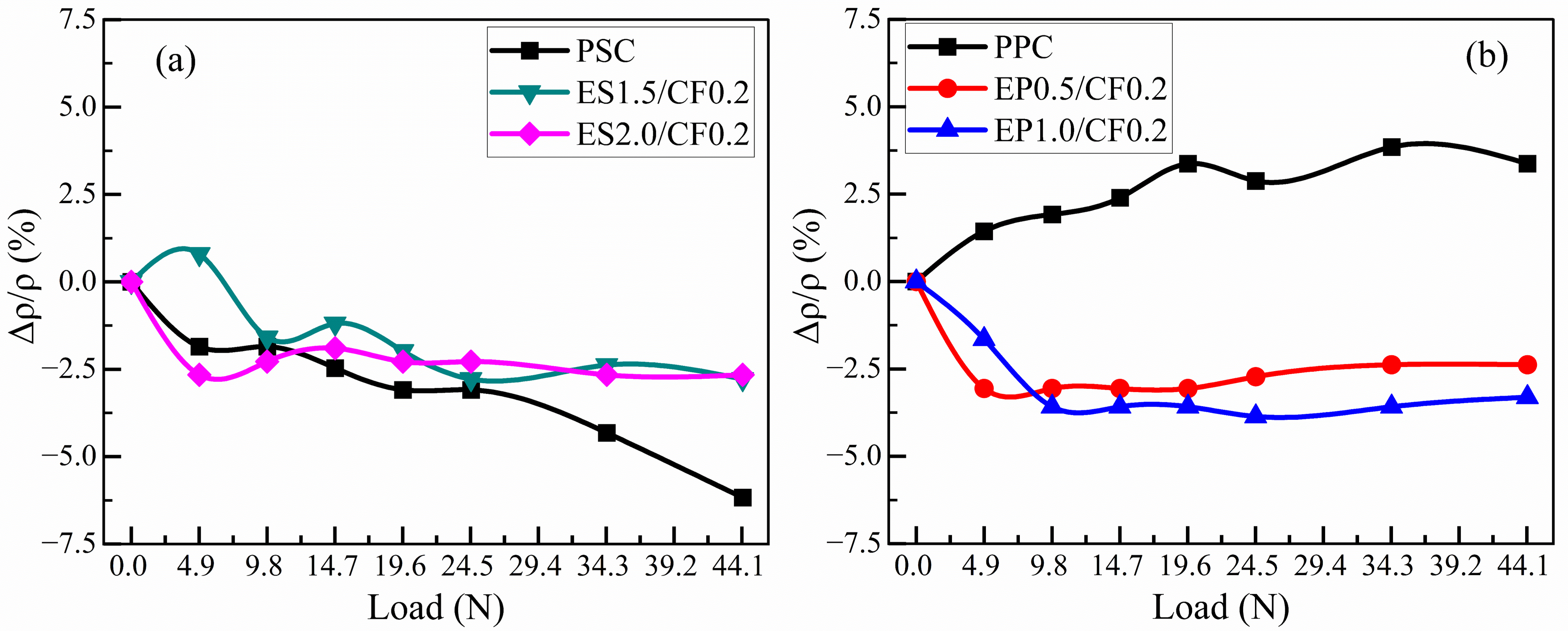}
    \caption{Load dependent fractional change in resistivity (FCR=$\frac{\Delta\rho}{\rho}$(\%)) for (a) PSC+EG+CF, (b) PPC+EG+CF after 28 days of curing. The samples were completely dried in hot air oven at 250$^{\circ}$C after curing.}
    \label{fig9}
\end{figure}
\section{Conclusion}
The structural, physical, mechanical, and electrical properties of expandable-graphite-modified Portland Slag Cement (PSC) and Portland Pozzolana Cement (PPC) composites were investigated, together with the influence of incorporating carbon fiber (CF) and superplasticizer (SP) into the EG-containing cement matrices. XRD and FTIR showed that EG addition did not produce detectable new crystalline reaction products, while FESEM revealed graphite flakes distributed within the examined hydrated-matrix regions. The physical-property measurements showed moderate variations in apparent fineness, normal consistency, and setting time, with all compositions remaining within the relevant Indian Standard limits. The mechanical response shows stronger dependence on the binder type. ES0.5 retained a 28-day compressive strength of 37.64 MPa, corresponding to only a 1.2\% decrease relative to pristine PSC. Higher EG contents progressively reduced the strength of the PSC-based mortars. In contrast, the PPC series showed better strength retention at higher EG loading, and EP2.5 achieved the highest 28-day strength of 40.42 MPa; however, the resistivity values in these composites were moderate to high. The incorporation of the EG+CF produces a substantial reduction in electrical resistivity relative to selected EG-only compositions along with improved compressive strength. The electrical response exhibits a pronounced dependence on filler concentration and cement composition, suggesting that the connectivity of the carbonaceous fillers plays an important role in determining the overall electrical transport behavior. The low resistivity observed in the cement composites may be attributed to the fact that CF facilitates electrical connections between otherwise separated graphite-containing regions. Temperature-dependent measurements demonstrate a maximum fractional change in resistance upto $\sim$ 84\% for a temperature range between 30$^{\circ}$-250$^{\circ}$ for PSC+EG+CF composite. A FCR values of $\sim$ 4\% is obtained for a small load of 45\,N in PPC+EG+CF composite. The temperature and load-dependent resistivity in these hybrid composites may paves new directions for sustainable and sensitive cement composites and hence promising for structural health monitoring.\\
\section*{Conflicts of interest}
There are no conflicts to declare.
\section*{Acknowledgements}
Mohammad Irshad Ansari acknowledge Ministry of Education for Financial support. Authors also thank J K Lakshmi Cement Durg and CIF IIT Bhilai for providing the experimental facility for this work.\\

\section*{Data Availability Statement}
Data for the manuscript will be made available upon reasonable request from the corresponding author. \\
\bibliographystyle{elsarticle-num}
\bibliography{ref}
\end{document}